\documentclass[journal,twoside,web]{ieeecolor}
\usepackage{color}
\usepackage{generic}
\usepackage{cite}
\usepackage{amsmath,amssymb,amsfonts}
\usepackage{bm}
\usepackage{algorithm}
\usepackage{graphicx}
\usepackage{textcomp}
\usepackage{subcaption}
\usepackage{mathtools}
\usepackage{titlesec}
\usepackage{algorithm}
\usepackage[noend]{algpseudocode}
\usepackage{tabularx}
\usepackage{array}
\usepackage{url}
\usepackage{hyperref}
\usepackage{booktabs}
\usepackage{multirow}

\newtheorem{theorem}{Theorem}
\newtheorem{lemma}{Lemma}
\newtheorem{definition}{Definition}
\newtheorem{assumption}{Assumption}
\newtheorem{remark}{Remark}

\hypersetup{hidelinks=true}
\def\BibTeX{{\rm B\kern-.05em{\sc i\kern-.025em b}\kern-.08em
    T\kern-.1667em\lower.7ex\hbox{E}\kern-.125emX}}
\begin{document}
\title{Finite-Time Distributed Circumnavigation with Bearing-Based Control under Limited Target Information}
\author{Kushal P. Singh$^{1}$, \IEEEmembership{Member, IEEE}, and Twinkle Tripathy$^{2}$ Senior, \IEEEmembership{Member, IEEE}
\thanks{``This work was not supported by any organisation.'' }
\thanks{$^{1}$Kushal P. Singh is a research scholar and $^{2}$Twinkle Tripathy is an assistant professor with the Department of Electrical Engineering, Indian Institute of Technology Kanpur,
        Kanpur-208016, India
        {\tt\small kushalp20@iitk.ac.in}, {\tt\small ttripathy@iitk.ac.in}}
}

\maketitle

\begin{abstract}
In this paper, we study the circumnavigation of a stationary target by a heterogeneous group of $n$ unicycle agents that move at constant, possibly different, linear speeds and are steered only through their angular speeds. Only some agents, the \textit{leaders}, can measure the range and bearing of the target; the \textit{followers} can measure only the bearing and relative heading of one neighbour and receive a one-bit flag from it. We propose a continuous range-and-bearing guidance law for the leaders so that they reach the desired circle in finite time, remain outside a prescribed safety disc around the target, and have explicitly bounded angular speed. Convergence holds from all initial conditions outside a closed set of zero measure. For the followers, we show that the target location can be reconstructed exactly from the bearings of a settled neighbour collected over an arbitrarily short window, without range measurements or a common reference frame. Together, these results yield a sequential scheme in which every agent, and hence the group, settles in finite time, with an explicit bound on the settling time. Simulation studies illustrate the results.
\end{abstract}


\section{Introduction}
\label{sec:Intro}
\begin{figure*}
    \centering
        \begin{subfigure}[b]{0.33\textwidth}
        \centering    
        \includegraphics[width=\linewidth]{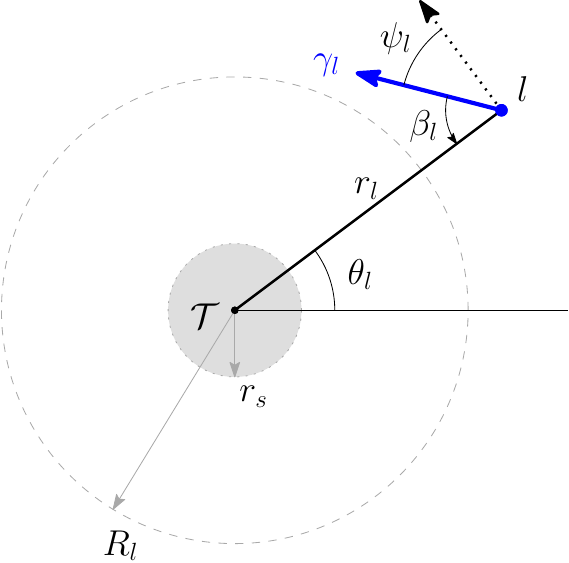}
        \caption{}
        \label{fig:lead_rel_tar}
    \end{subfigure}
    \hspace{15mm}
    \begin{subfigure}[b]{0.39\textwidth}
        \centering
        \includegraphics[width=\linewidth]{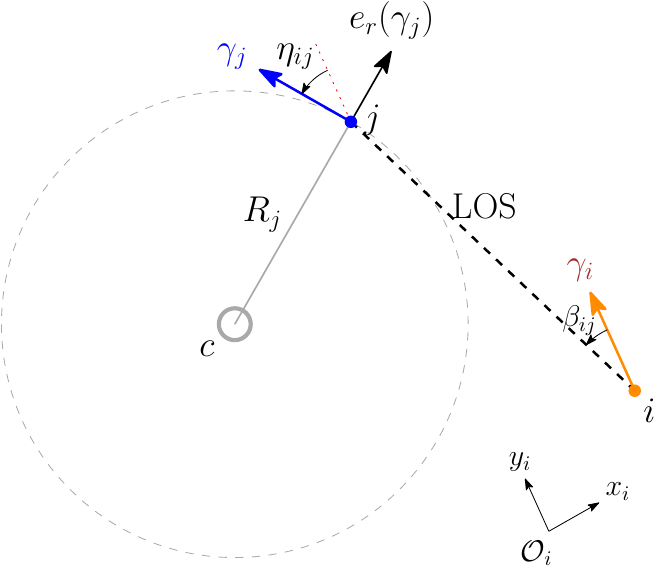}  
        \caption{}
        \label{fig:foll_obs_pair}
    \end{subfigure}
    \caption{Engagement geometry. (a) Leader $l$ relative to the target $\mathcal{T}$: range $r_l$, polar angle $\theta_l$, heading $\gamma_l$, bearing $\beta_l$ of the target measured from the heading, and the heading error $\psi_l=\pi/2-\beta_l$ with respect to the counter-clockwise (CCW) tangent (dotted arrow). The dashed circle is the desired circle of radius $R_l$ and the shaded disc is the safety disc of radius $r_s$. (b) Follower $i$ observing its parent $j$, which moves on a circle with centre $c$: line-of-sight (LOS) bearing $\beta_{ij}$, relative heading $\eta_{ij}$, and outward radial unit vector $\bm{e}_r(\gamma_j)$. All quantities computed by $i$ are expressed in its own odometry frame $\mathcal{O}_i$.}
    \label{fig:eng_geom}
\end{figure*}

Circumnavigation refers to one or more agents moving on circular paths centred at a target of interest (see Fig.~\ref{fig:eng_geom}). It is a basic primitive in surveillance and reconnaissance, where it provides persistent observation of the target from all aspect angles. For example, around a plume source or a wildfire front; in escorting and protecting an asset; in relaying communications through agents orbiting a ground node; and in multi-robot firefighting~\cite{Yu2022CooperativeCircumnavigation,Lu2020,GHOMMAM2022100702}. Cooperative circumnavigation by several agents improves coverage of the target, makes the mission more robust to individual agent failures, and enables tasks such as cooperative localisation~\cite{deghat2014localization,sui2024collision}. Unicycle agents with constant forward speed are representative of fixed-wing aircraft, marine vessels and many ground robots, and controlling only their turn rates is attractive in practice~\cite{TRIPATHY2024111315}. It makes the problem harder, however, because the vehicles cannot stop or slow down to wait for each other.

\textit{Why bearing measurements?} Bearings are provided by passive and inexpensive sensors such as monocular cameras, direction-finding antennas, and acoustic arrays. These sensors do not emit energy, which matters in covert operations; they are lightweight and low-power; and they continue to work in GPS-denied environments. Ranges, on the other hand, are not directly available from a single camera, require active sensors (lidar, radar, ultra-wideband) or stereo baselines and degrade quickly with distance. In large groups, it is therefore natural to equip only a few agents with a target sensor that provides range and bearing, while the other agents carry only cameras that observe a neighbouring agent. This is the setting considered in this paper.

\textit{Related work.} Existing approaches can be grouped as follows: (i) \textit{Single-agent circumnavigation with range or position information} includes range-only designs for unicycles~\cite{milutinovic2017coordinate,dong2021coordinate,wang2024target}, Lyapunov guidance vector fields for standoff tracking~\cite{lawrence2008lyapunov,frew2008coordinated}, and recent safety-aware range-based designs that use barrier functions~\cite{bhati2025safe,singh2025range}. These results are asymptotic or exponential. (ii) \textit{Bearing-only localisation and circumnavigation}, where the target position is estimated from bearings while the agent circumnavigates it~\cite{deghat2014localization,hashemi2015unmanned, Yu2019BearingOnlyCircumnavigation,greiff2021target,Qi2025MaximumCircumnavigation,sui2024unbiased}; finite-time and predefined-time designs have recently been proposed for agents that all measure the target bearing~\cite{sui2024collision,sui2025predefined}. Finite-time localisation and multi-orbit circumnavigation with bearing-only measurements has also been obtained for agents that know their own positions~\cite{ma2023finite}. In passive target motion analysis (TMA), a source moving on a circle has been localised from bearings measured by a non-manoeuvring observer, with observability conditions and a maximum-likelihood estimator~\cite{clavard2013target}. (iii) \textit{Cyclic pursuit and circular formation of unicycles}~\cite{TRIPATHY2024111315,limited_communication,marshall2004formations,sinha2007generalization,ramirez2010distributed,el2012distributed,seyboth2014collective,zheng2015distributed}, which mostly yield asymptotic and often local guarantees. (iv) \textit{Target enclosing by multi-agent systems,} including moving targets with unknown velocity~\cite{ju2021enclosing,ju2023enclosing}, input constraints and disturbances handled through model predictive control~\cite{ju2022mpc}, connectivity and collision constraints~\cite{zheng2026target}, onboard estimation of quadrotors~\cite{liu2025cooperative}, and settings in which only a root agent of a directed spanning tree tracks the target~\cite{yu2018circular,yu2018distributed}. These works use relative positions (range and bearing) between agents to sense the target, and provide asymptotic convergence. (v) \textit{Finite-time circumnavigation} has been achieved for multiple agents with velocity constraints under a directed topology~\cite{zhang2020distributed}, for second-order agents~\cite{zhang2023finite}, and, through backstepping, for non-holonomic robots evenly spaced on a common circle~\cite{zhang2019distributed}. (vi) \textit{Finite-time stability} of continuous autonomous systems was put on rigorous footing by Bhat and Bernstein~\cite{bhat2000finite,bhat1998continuous,bhat2005geometric}, building on~\cite{haimo1986finite}; fixed-time variants are discussed in~\cite{polyakov2011nonlinear}, and finite-time bearing-only formation control in~\cite{van2018finite,zhao2015bearing}.

\emph{Gap and motivation.} When only some agents know the target, the guarantees of the whole group are usually obtained by a cascade argument; a follower is analysed as if its neighbour were already on its circular path, and the conclusion is then propagated along the information graph. If each stage converges only asymptotically, a neighbour is never exactly on its circular path, and the cascade argument requires additional stability estimates that are rarely provided. Moreover, for the constant-speed unicycles the state space contains the circle $\mathbb{S}^1$ of headings, and no continuous feedback can make an equilibrium globally asymptotically stable on such a space~\cite{bhat2000topological}. To the best of our knowledge, none of these finite-time designs considers constant-speed unicycles controlled only through their angular speeds together with a safety constraint around the target, and none relies only on bearings and a one-bit flag between agents. Therefore, in this paper, we address the problem with the explicit aim of finite-time convergence of every agent. Our major contributions are summarised as follows:
\begin{itemize}
    \item \textit{Finite-time leader guidance with range and bearing:} We propose a new continuous guidance law for constant-speed unicycles that uses the target range and bearing. A Lyapunov function shows that the law keeps the leader outside a prescribed safety disc around the target and bounds its turn rate explicitly. Then, we show that the desired radius is reached in finite time from every initial condition outside a closed set of zero measure, which is optimal for continuous feedback.
    \item \textit{Bearing-only localisation in finite time:} A follower that measures only the bearing and the relative heading of a settled neighbour reconstructs exactly, by linear least squares over an arbitrarily short window, the centre (i.e., the target location) and the radius of the neighbour's circle in its own odometry frame. No range, no knowledge of the neighbour's speed and no common reference frame is needed.
    \item \textit{Finite-time circumnavigation of the whole group:} A sequential activation scheme driven by a single-bit ``settled'' flag guarantees that every agent reaches its desired circle in finite time, and gives an explicit bound on the settling time of the whole group. There is no restriction on the ratio of the agents' speeds, and the final configuration consists of rigidly rotating concentric formations.
\end{itemize}

The remainder of the paper is organised as follows: Section \ref{sec:prelim} collects the notation and finite-time stability tools. Section \ref{sec:prob_form} formulates the problem. Section~\ref{sec:lead} presents the leader law, and Section~\ref{sec:foll_guid} presents the follower algorithm and the group result. Simulation results are reported in Section~\ref{sec:sim} and conclusions in Section~\ref{Sec:Conclusion}.
\section{Preliminaries}
\label{sec:prelim}
\textit{Notation.} Vectors are written in bold and scalars in normal font; $(\cdot)^{\top}$ denotes the transpose. For $\theta \in \mathbb{R}$, $\bm{e}(\theta)\coloneqq [\cos{\theta}, \sin{\theta}]^\top$, and $\bm{J}=\left[\begin{smallmatrix}0&-1\\1&0\end{smallmatrix}\right]$ rotates vectors by $+\pi/2$. For $\bm{a},\bm{b}\in \mathbb{R}^2$, $\bm{a}\times\bm{b}\coloneqq a_1b_2-a_2b_1$. For $x\in \mathbb{R}$ and $\alpha>0$, $\text{sig}^\alpha (x)\coloneqq \text{sign}(x)|x|^\alpha$; this function is continuous, and it is non-Lipschitz at $x=0$ when $\alpha<1$. The circle of headings is denoted by $\mathbb{S}^1$. 

\textit{Graph theory.} A directed graph is a pair $\mathcal{G}=(\mathcal{V},\mathcal{E})$, with node set $\mathcal{V}=\{1,\dots,n\}$ and edge set $\mathcal{E}\subseteq \mathcal{V}\times \mathcal{V}$. For edge $(i,j) \in \mathcal{E}$, node $j$ is an out-neighbour of $i$ and $i$ is an in-neighbour of $j$. A node without outgoing edges is a \emph{sink}. A directed path from $i$ to $j$ is a sequence of edges $(i,k_1),(k_1,k_2),...,(k_m,j)$.

\textit{Finite-time stability.} Consider $\bm{\dot{x}}=\bm{f}(\bm{x})$ with $\bm{f}:\mathcal{D} \to \mathbb{R}^m$ continuous on open set $\mathcal{D} \ni \bm{0}$, $\bm{f(0)}=\bm{0}$, and unique solutions in forward time for initial conditions in $\mathcal{D}\setminus{\{\bm{0}\}}$. Following Def. $2.2$ in~\cite{bhat2000finite}, the origin is finite-time stable (FTS) if it is Lyapunov stable and there is an open neighbourhood $\mathcal{N} \subseteq \mathcal{D}$ of the origin and a settling-time function $T:\mathcal{N} \setminus \{ \bm{0} \} \to (0,\infty)$ such that every solution starting at $\bm{x}_0 \in \mathcal{N} \setminus \{\bm{0}\}$ stays in $\mathcal{N} \setminus \{\bm{0}\}$ on $[0,T(\bm{x}_0))$ and converges to $\bm{0}$ as $t\to T(\bm{x}_0).$ In that case the solution remains at the origin for all $t\geq T(\bm{x}_0)$ (\cite{bhat2000finite}, Prop. 2.3), and $T$ is continuous on $\mathcal{N}$ if and only if it is continuous at the origin (\cite{bhat2000finite}, Prop. 2.4). Finite-time convergence is impossible for locally Lipschitz vector fields: solutions of such systems are unique backwards in time, so a solution that reaches an equilibrium at a finite time must have been at that equilibrium all along. 

\textit{Homogeneity.} Given weights $r_1,...,r_m>0$, the dilation is $\Delta_\varepsilon(\bm{x})\coloneqq (\varepsilon^{r_1}x_1,...,\varepsilon^{r_m}x_m)$, $\varepsilon>0$. A continuous vector field $\bm{f}$ is homogeneous of degree $d$ if $f_k(\Delta_{\varepsilon}\bm{x})=\varepsilon^{d+r_k}f_k(\bm{x})$ for all $k,\bm{x}$ and $\varepsilon>0$. The following three results are used in Section~\ref{sec:lead}. The following results are used later in the paper.

\begin{lemma}[\cite{bhat2005geometric}]
\label{lem:FTS} 
Let $\bm{f}$ be continuous and homogeneous of degree $d$, with forward unique solutions away from the origin. The origin is FTS if and only if it is asymptotically stable and $d<0$. In that case it is globally FTS.
\end{lemma}

\begin{lemma}[Homogeneous approximation~\cite{bhat2005geometric,hong2001output}]
\label{lem:hom_app.}
Let $\bm{f}=\bm{f}^h+\tilde{\bm{f}}$, where $\bm{f}^h$ is continuous, homogeneous of degree $d<0$ with respect to the weights $(r_1,...,r_m)$, and has an asymptotically stable origin; $\tilde{\bm{f}}$ is continuous with $\tilde{\bm{f}}(\bm{0})=\bm{0}$, and $\lim_{\varepsilon \to 0^+}\varepsilon^{-(d+r_k)}\tilde{f}_k(\Delta_{\varepsilon}\bm{x})=0$ uniformly on compact subsets of $\mathbb{R}^m \setminus \{\bm{0}\}$, $k=1,...,m$. If $\dot{\bm{x}}=\bm{f}(\bm{x})$ has forward unique solutions away from the origin, then the origin is locally FTS and the settling time function is continuous at the origin.  
\end{lemma}

\begin{lemma}[Uniqueness under transversality~\cite{kawski1989stabilization,filippov1964differential}]
\label{lem:uniqueness} 
Let $\bm{f}$ be continuous on $\mathcal{D}$ and locally Lipschitz on $\mathcal{D} \setminus \Gamma$, where $\Gamma$ is a finite union of embedded curves (in the plane). If $\bm{f}$ is transversal to $\Gamma$ at every point of $\Gamma \setminus{\{\bm{0}\}}$, then solutions are unique in forward time for all initial conditions in $\mathcal{D}\setminus \{\bm{0}\}$.
\end{lemma}
\section{Problem formulation}
\label{sec:prob_form}
In this section, we introduce the agent model, the information available to the leaders and the followers, and the objective.
\subsection{Agent model and relative geometry}
\label{subsec:mod_rel_geo}
We consider $n$ agents with unicycle kinematics
\begin{equation}
\label{eq:uni_kin}
\dot{\bm{p}}_i = v_i \bm{e}(\gamma_i), \quad
\dot{\gamma}_i = u_i , \quad
i\in \mathcal{V} = \{1,...,n\},
\end{equation}
where $\bm{p}_i\in \mathbb{R}^2$ is the position, $\gamma_i \in \mathbb{S}^1$ is the heading, $v_i>0$ is the constant forward speed, and the turn rate $u_i\in \mathbb{R}$ is the only control input. The speeds may differ from agent to agent, and no ordering among them is assumed. Without loss of generality, the stationary target $\mathcal{T}$ is located at the origin.

\textit{Relative to the target.} Let $r_i\coloneqq\|\bm{p}_i\|$ and $\bm{p}_i=r_i\bm{e}(\theta_i)$. The bearing of the target measured from the heading is $\beta_i\coloneqq \theta_i+\pi-\gamma_i$ (see Fig.~\ref{fig:lead_rel_tar}). We define the heading error with respect to the counter-clockwise tangent
\begin{equation}
    \label{eq:head_err}
    \psi_i \coloneqq \gamma_i-\theta_i-\frac{\pi}{2}=\frac{\pi}{2}-\beta_i,
\end{equation}
so that $\psi_i=0$ when agent $i$ moves counter-clockwise (CCW) tangentially to a circle centred at $T$, $\psi_i=\pi/2$ when it heads straight towards $T$, $\psi_i=-\pi/2$ when it heads away from $T$, and $\psi_i=\pm \pi$ when it moves clockwise (CW) tangentially. Differentiating for $r_i>0$,
\begin{equation}
    \label{eq:uni_pol}
    \dot{r}_i = -v_i \sin{\psi_i}, \quad
    \dot{\psi}_i = u_i-\frac{v_i}{r_i}\cos{\psi_i}.
\end{equation}
Agent $i$ moves on the CCW circle of radius $R$ centred at $T$ if and only if $r_i \equiv R$ and $\psi_i \equiv0$, in which case $u_i \equiv v_i/R$.

\textit{Relative to another agent.} The line-of-sight (LOS) angle $\lambda_{ij}$ from agent $i$ to agent $j$ is defined by $\bm{p}_j-\bm{p}_i=r_{ij}\bm{e}(\lambda_{ij})$, where $r_{ij}=\|\bm{p}_j-\bm{p}_i\|$ is the inter-agent distance. Agent $i$ measures, in its body frame, the bearing $\beta_{ij} \coloneqq \lambda_{ij}-\gamma_i$ and the relative heading $\eta_{ij} \coloneqq \gamma_j-\gamma_i$ (see Fig.~\ref{fig:foll_obs_pair}).

Every agent knows its own speed $v_i$ and its commanded control input $u_i$. Integrating eqn.~\eqref{eq:uni_kin} from the pose $(\bm{0},0)$, agent $i$ obtains its pose $(\hat{\bm{p}}_i,\hat{\gamma}_i)$ in a private inertial frame $\mathcal{O}_i$ whose origin and x-axis coincide with its initial position and heading. In $\mathcal{O}_i$, the LOS angle and the heading of $j$ are $\hat{\lambda}_{ij}=\hat{\gamma}_i+\beta_{ij}$ and $\hat{\gamma}_j=\hat{\gamma}_i+\eta_{ij}$. No common reference frame is shared by the agents. 
\subsection{Leaders, followers and interaction graphs}
\label{subsec:lead_fol_grap}
The agents are partitioned into \emph{leaders} $\mathcal{L}$, which measure the range $r_l$ and the bearing $\beta_l$ of the target, and \emph{followers} $\mathcal{F}=\mathcal{V}\setminus \mathcal{L}$, which cannot sense the target.
\begin{definition}[Sensing graph]
    \label{Def:sensing graph}
    The sensing graph $\mathcal{G}_s=(\mathcal{V},\mathcal{E}_s)$ is determined by the sensing range $d_s>0$ (and if applicable, the field of view) of the bearing sensors at $t=0$: $(i,j)\in \mathcal{E}_s$ if and only if $\|\bm{p}_j(0)-\bm{p}_i(0)\|\leq\rho_s$ and agent $j$ is visible to agent $i$.
\end{definition}
The sensing graph only records which agents can see each other. Each follower uses one of them, its parent, which defines the information graph.
\begin{definition}[Information graph]
    \label{def:info_graph}
    The information graph $\mathcal{G}_c=(\mathcal{V},\mathcal{E}_c)$, $\mathcal{E}_c \subseteq \mathcal{E}_s$, is selected once $t=0$ and kept fixed for all $t\geq0$. Every follower $i$ selects as its parent $\text{par}(i)$ the closest agent it can sense in $\mathcal{G}_s$ (ties are broken arbitrarily), and the leaders are sinks. An edge $(i,j)\in \mathcal{E}_c$ means that $i$ measures $\beta_{ij}$ and $\eta_{ij}$ and listens to a one-bit flag $F_j \in  \{0,1\}$ broadcast by $j$.
\end{definition}

The flag $F_j$ is the only information transmitted. It is set to $1$ by agent $j$ once it has reached its desired circle, and can be implemented by any low-bandwidth link within the communication range, or even visually, for example with an LED. In particular, no position, range, speed or target information is exchanged.

\begin{assumption}
    \label{assum:path}
    At $t=0$, every follower has a directed path in $\mathcal{G}_c$ to a leader. 
\end{assumption}

Since every follower has exactly one out-neighbour, Assumption~\ref{assum:path} implies that $\mathcal{G}_c$ is a forest of in-trees rooted at the leaders, and therefore contains no cycles. The \emph{depth} $\delta(i)$ of an agent is the number of edges on its path to its leader $l(i)$; the leaders have depth $0$. Assumption~\ref{assum:path} only needs to hold at $t=0$, because $\mathcal{G}_c$ is not recomputed. If the nearest neighbour rule of Definition~\ref{def:info_graph} were to create a cycle, a layered selection, in which each follower chooses the nearest sensed agent among those already connected to a leader, produces a forest whenever $\mathcal{G}_s$ contains a path from every follower to a leader. The follower algorithm relies only on the data in the following assumption.

\begin{assumption}
    \label{assum:data_rec}
    For every follower $i$ with parent $j=\text{par}(i):$ (a) agent $i$ receives $F_j$; (b) agent $i$ measures $\beta_{ij}(t)$ and $\eta_{ij}(t)$ whenever $r_{ij}(t)>0$. 
\end{assumption}
\subsection{Objective}
\label{subsec:obj}
Every leader $l$ is assigned a circumnavigation radius $R_l$ and a safety radius $r_{s,l} \in [0,R_l)$, and it revolves CCW with angular rate $\omega_l\coloneqq v_l/R_l$. A follower in the tree of leader $l(i)$ has to circumnavigate with the same angular rate, so its radius is 
\begin{equation}
    \label{eq:R_i}
    R_i \coloneqq \frac{v_i}{\omega_{l(i)}}=\frac{v_i}{v_{l(i)}}R_{l(i)}, \qquad i\in \mathcal{F}.
\end{equation}

\textit{Problem.} Design a leader law $u_l=u_l(r_l,\beta_l)$ and a follower algorithm that uses only $\beta_{i,\text{par}(i)}$, $\eta_{i,\text{par}(i)}$, $F_{\text{par}(i)}$ and the agent's own odometry such that there exists a finite time $T^\star$ with
\begin{equation}
    \label{eq:obj}
    r_i(t)=R_i \quad \text{and} \quad \psi_i(t)=0 \qquad \forall t \geq T^\star, \quad \forall i \in \mathcal{V},
\end{equation}
and every leader satisfies $r_l(t)>r_{s,l}$ for all $t\geq 0$. 
\section{Finite-time leader guidance using range and bearing}
    \label{sec:lead}
    Consider a leader with speed $v$, circumnavigation radius $R$ and safety radius $r_s \in [0,R)$ (the index $l$ is dropped in this section). let $\rho \coloneqq r-R \in (r_s-R, \infty)$ denote the range error. Fix $a \in (0,1)$ and let 
    \begin{equation}
        \label{eq:b}
        b \coloneqq \frac{a}{2-a} \in (0,1).
    \end{equation}

\textit{Shaping functions.} The range shaping function $\sigma : (r_s-R,\infty) \to \mathbb{R}$ is any function satisfying:
\begin{enumerate}
    \item [(S1)] $\sigma$ is continuous, locally Lipschitz on $(r_s-R,\infty)\setminus \{0\}$, and $\rho\sigma(\rho)>0$ for all $\rho \neq 0$;
    \item [(S2)] $H(\rho)\coloneqq \int_{0}^\rho \sigma(s)\text{d}s \to \infty$ as $\rho \to \infty$ and as $\rho \to (r_s-R)^+$;
    \item [(S3)] there is $k_1>0$ such that $\lim_{\rho \to 0}\left(\sigma(\rho)-k_1 \text{sig}^b(\rho)\right)/|\rho|^b=0.$
\end{enumerate}

A choice used throughout the paper is 
\begin{equation}
    \label{eq:shap_range}
    \sigma(\rho)= s_\infty \frac{\text{sig}^b(\rho/ \ell)}{1+|\rho / \ell|^b}+c_b\frac{\text{min}\{\rho,0\}}{(r-r_s)(R-r_s)},
\end{equation}
where $r=R+\rho$ and $s_\infty,\ell,c_b>0.$ It satisfies conditions (S1) - (S3) with $k_1=s_\infty\ell^{-b}$. The first term saturates at $s_\infty$ far from the desired circle, so the far-field turn rate is bounded and $H$ grows linearly. The second term vanishes outside the desired circle and behaves like $-c_b/(r-r_s)$ near the safety circle, so $H$ grows logarithmically there; this provides a barrier. The heading shaping function is 
\begin{equation}
    \label{eq:shap_head}
    g(\psi) \coloneqq \text{sig}^a\left(\sin{(\psi/2)}\right) \cos(\psi/2).
\end{equation}
It is $2\pi$-periodic and continuous on $\mathbb{S}^1$ (both factors change sign under $\psi \to \psi +2\pi$), smooth except at $\psi=0$, satisfies $g(\pm \pi)=0$, $|g|\leq g_{\text{max}}\coloneqq (a/(1+a))^{a/2}(1+a)^{-1/2}$, and
\begin{equation}
    \label{eq:tan_psi}
    \tan{(\psi/2)}g(\psi)=|\sin(\psi/2)|^{1+a}, \qquad \psi \in (-\pi,\pi).
\end{equation}

\textit{Leader guidance law.} With $k>0$, the proposed guidance law is 
\begin{equation}
    \label{eq:lead_guid}
    u=\frac{v}{r}\cos \psi+v\sigma(r-R)(1+\cos \psi)-kg(\psi).
\end{equation}
It uses range $r$ and, through eqn.~\eqref{eq:head_err}, the bearing $\beta$ of the target. By eqn.~\eqref{eq:uni_pol}, the derivative of the state $\bm{x}\coloneqq (\rho,\psi)$ is
\begin{equation}
    \label{eq:lead_polar}
    \dot{\rho}=-v\sin \psi, \qquad \dot{\psi}=v\sigma(\rho)(1+\cos{\psi})-kg(\psi).
\end{equation}
The state space is $\mathcal{X}\coloneqq (r_s-R,\infty)\times\mathbb{S}^1$. We further define the open set $\mathcal{D}\coloneqq(r_s-R,\infty)\times(-\pi,\pi)$ and its complement $\mathcal{E}\coloneqq \{(\rho,\psi) \in \mathcal{X} : \psi=\pi\}$, which consists of the CW tangential headings. The candidate Lyapunov function is
\begin{equation}
    \label{eq:lyap_cand}
    V(\rho,\psi)\coloneqq H(\rho)+\ln{\frac{2}{1+\cos{\psi}}}, \qquad (\rho,\psi)\in \mathcal{D}.
\end{equation}

For $c\geq0$, define the sublevel set, the smallest attainable range, and a control input bound:
\begin{equation}
    \label{eq:Omega_c}
    \begin{aligned}
        \Omega_c &\coloneqq \{\bm{x}\in\mathcal{D}:V(\bm{x})\leq c\},\\
        r_{\min}(c) &\coloneqq R+\min\{\rho:H(\rho)\leq c\},\\
        U(c) &\coloneqq \frac{v}{r_{\min}(c)}+2v\max_{H(\rho)\leq c}|\sigma(\rho)|+k\,g_{\max}.
    \end{aligned}
\end{equation}
The next theorem shows that the law keeps the leader safe with a bounded turn rate, drives it to the desired circle in finite time from $\mathcal{D}$, and that the excluded set $\mathcal{E}$ cannot be avoided by any continuous law.

\begin{theorem}[Finite-time leader guidance]
    \label{thm:lead_guid}
    Consider a leader governed by the kinematics defined in eqn.~\eqref{eq:uni_kin}, let $a\in(0,1)$, $k>0$, and let $\sigma$ satisfy (S1)--(S3). For a leader under the guidance law defined in eqn.~\eqref{eq:lead_guid}:
    \begin{enumerate}
        \item [(i)] \emph{Safety and boundedness.} For every $\bm{x}(0)\in\mathcal{D}$, the solution of~\eqref{eq:lead_polar} is unique, exists on $[0,\infty)$ and stays in $\Omega_c$, $c=V(\bm{x}(0))$. Hence, for all $t\geq0$,
        \begin{equation}
            \label{eq:lead_limits}
            \begin{aligned}
                r(t)&\geq r_{\min}(c)>r_s, \qquad |u(t)|\leq U(c),\\
                |\psi(t)|&\leq 2\arccos\big(e^{-c/2}\big)<\pi.
            \end{aligned}
        \end{equation}
        \item [(ii)] \emph{Finite-time convergence.} The origin $\bm{x}=\bm{0}$, i.e., the CCW circle of radius $R$, is finite-time stable with domain of attraction $\mathcal{D}$, and its settling-time function $T:\mathcal{D}\to[0,\infty)$ is continuous.
        \item [(iii)] \emph{Exception set.} $\mathcal{E}$ has zero Lebesgue measure, consists of equilibria (CW circular motions), and is invariant and repelling; no solution starting in $\mathcal{D}$ reaches it. No continuous feedback $u(r,\psi)$ renders the circle globally asymptotically stable on $\mathcal{X}$.
    \end{enumerate}
\end{theorem}
\begin{proof} We proceed in the following steps:

    \emph{Step $1$ (Lyapunov function).}
    $V$ is $C^1$ on $\mathcal{D}$, because $H'=\sigma$ is continuous and $\ln(2/(1+\cos \psi))$ is smooth on $(-\pi,\pi)$. By condition (S1), $H(\rho)>0$, for $\rho \neq 0$, hence $V(\bm{0})=0$ and $V>0$ on $D\setminus\{\bm{0}\}$. By condition (S2), and since $\ln(2/(1+\cos \psi))\to \infty$ as $\psi \to \pm \pi$, $V$ diverges at the boundary of $\mathcal{D}$, so every sublevel set $\Omega_c$ is compact and contained in $\mathcal{D}$. Using $\partial V/\partial\rho=\sigma(\rho)$, $\partial V/\partial \psi=\sin\psi/(1+\cos\psi)=\tan(\psi/2)$, the identity $\tan(\psi/2)(1+\cos\psi)=\sin\psi$ and eqn.~\eqref{eq:tan_psi}, the derivative of $V$ along eqn.~\eqref{eq:lead_polar} is
    \begin{equation}
    \label{eq:V_dot}
        \begin{aligned}
            \dot{V} &=-v\sigma\sin\psi+\tan{\frac{\psi}{2}}\left[v\sigma(1+\cos\psi)-k g(\psi)\right] \\
                    &=-k|\sin(\psi/2)|^{1+a}\leq0.
        \end{aligned}
    \end{equation}

    \emph{Step $2$ (uniqueness of solutions).} The right-hand side $\bm{f}$ of eqn.~\eqref{eq:lead_polar} is continuous on $\mathcal{X}$. On $\mathcal{D}$, it is locally Lipschitz except on $\Gamma_1\coloneqq\{\rho=0,\psi\neq0\}$ and $\Gamma_2\coloneqq\{\psi=0,\rho\neq0\}$, where $\sigma$ and $g$ fail to be Lipschitz. On $\Gamma_1$, $f_1=-v\sin\psi\neq0$ because $\psi \in (-\pi,\pi)\setminus \{0\}$; on $\Gamma_2$, $f_2=2v\sigma(\rho)\neq0$ by condition (S1). Hence $\bm{f}$ is transversal to $\Gamma_1 \cup \Gamma_2$, and Lemma~\ref{lem:uniqueness} gives forward uniqueness for all initial conditions in $\mathcal{D}\setminus\{\bm{0}\}$. Uniqueness at the origin follows from its Lyapunov stability as in~\cite{bhat2000finite}.

    \emph{Step $3$ (invariance, existence and safety).} By eqn.~\eqref{eq:V_dot}, $V$ is non-increasing, so $\Omega_c$ is forward invariant. Since $\Omega_c$ is compact, solutions exist on $[0,\infty).$ Moreover, the origin is Lyapunov stable. The inequality $H(\rho(t))\leq c$ gives the bound on $r(t)$, and $\ln(2/(1+\cos\psi(t)))\leq c$ is equivalent to $\cos^2(\psi(t)/2)\geq e^{-c}$, which gives the bound on $\psi(t)$. The bound on $|u|$ follows from eqn.~\eqref{eq:lead_guid} with $1+\cos\psi\leq 2$ and $|g|\leq g_{\max}$.

    \emph{Step $4$ (asymptotic convergence).} Uniqueness and continuity of $\bm{f}$ make the solutions a continuous semi-flow~\cite{bhat2000finite}, so LaSalle's invariance principle applies on $\Omega_c$. By eqn.~\eqref{eq:V_dot}, $\dot{V}=0$ if and only if $\psi=0$. A solution that remains in $\{\psi=0\}$ satisfies $\dot{\psi} \equiv0$, i.e., $2v\sigma(\rho)\equiv0$, so $\rho \equiv0$ by condition (S1). The largest invariant set in $\{\dot{V}=0\}$ is therefore the origin, and every solution starting in $\mathcal{D}$ converges to $\bm{0}.$ Together with Step $3$, the origin is asymptotically stable with domain of attraction $\mathcal{D}$.

    \emph{Step $5$ (local finite-time stability).} Use the weights $(r_1,r_2)=(2-a,1)$, so that $\Delta_{\varepsilon}(\rho,\psi)=(\varepsilon^{2-a}\rho,\varepsilon\psi)$, and split $\bm{f}=\bm{f}^h+\tilde{\bm{f}}$ with
    \begin{equation}
        \label{eq:f_h}
        \bm{f}^h(\rho,\psi)=\begin{bmatrix}
            -v\psi \\ 2vk_1\text{sig}^b(\rho)-k2^{-a}\text{sig}^a(\psi)
        \end{bmatrix}.
    \end{equation}
    Because $b(2-a)=a$, $f_1^h(\Delta_\varepsilon\bm{x})=\varepsilon f_1^h(\bm{x})$ and $f^h_2 (\Delta_\varepsilon\bm{x})= \varepsilon^af_2^h (\bm{x})$; hence $\bm{f}^h$ is homogeneous of degree $d=a-1<0$. With $y_1=\rho$ and $y_2=-v\psi$, from eqn.~\eqref{eq:f_h} $\dot{y}_1=y_2$, $\dot{y}_2=-2v^2k_1\text{sig}^b(y_1)-k2^{-a}v^{1-a}\text{sig}^a(y_2)$. This is the finite-time double-integrator controller of Bhat and Bernstein defined in~\cite{bhat1998continuous}. Its origin is globally asymptotically stable: $W\coloneqq \frac{2k_1}{1+b}|\rho|^{1+b}+\frac{1}{2}\psi^2$ is positive definite and radially unbounded, $\dot{W}=-k2^{-a}|\psi|^{1+a}\leq 0$ along $\bm{f}^h$, and LaSalle's argument of Step 4 applies. (Note that $W$ is, up to a factor $2$, the lowest order part of $V$.) Moreover, $\bm{f}^h$ has forward unique solutions away from the origin by Lemma~\ref{lem:uniqueness}, because $f_1^h=-v\psi\neq0$ on $\{\rho=0,\psi\neq 0\}$ and $f^h_2=2vk_1\text{sig}^b(\rho)\neq0$ on $\{\psi=0,\rho \neq 0\}$. By Lemma~\ref{lem:FTS}, the origin of $\dot{\bm{x}}=\bm{f}^h(\bm{x})$ is therefore globally FTS. For the remainder, $\tilde{f}_1=-v(\sin{\psi}-\psi)$ gives $\varepsilon^{-1}|\tilde{f}_1(\Delta_\varepsilon\bm{x})|\leq v\varepsilon^2|\psi|^3/6 \to 0$. Furthermore, $\tilde{f}_2=v(1+\cos{\psi})[\sigma(\rho)-k_1\text{sig}^b(\rho)]-vk_1\text{sig}^b(\rho)(1-\cos{\psi})-k[g(\psi)-2^{-a}\text{sig}^a(\psi)]$. Dividing by $\varepsilon^a=\varepsilon^{d+r_2}$, the first term tends to zero by condition (S3) (note $|\varepsilon^{2-a}\rho|^b=\varepsilon^a|\rho|^b$), the second because $1-\cos{(\varepsilon \psi)} \to 0$, and the third because $\varepsilon^{-a}g(\varepsilon \psi)=\text{sig}^a(\varepsilon^{-1} \sin (\varepsilon \psi/2))\cos{(\varepsilon \psi/2)} \to 2^{-a}\text{sig}^a(\psi)$. All limits are uniform on compact subsets of $\mathbb{R}^2 \setminus \{\bm{0}\}$. By Lemma~\ref{lem:hom_app.}, whose uniqueness hypothesis holds by Step $2$, the origin of eqn.~\eqref{eq:lead_polar} is locally FTS, and its settling time function is continuous at the origin.

    \emph{Step $6$ (finite-time convergence from $\mathcal{D}$).} Let $\mathcal{N}$ be a neighbourhood of the origin on which Step $5$ applies. By Step $4$, every solution starting in $\mathcal{D}$ enters $\mathcal{N}$ at some finite time $t_1$, and reaches the origin no later than $t_1+T(\bm{x}(t_1))$; it stays there afterwards (\cite{bhat2000finite}, Prop. $2.3$). Together with Lyapunov stability, this shows that the origin is FTS with $\mathcal{N}=\mathcal{D}$. Since the settling time function is continuous at the origin, it is continuous on $\mathcal{D}$ (\cite{bhat2000finite}, Prop. $2.4$ $(ii)$). This proves part~$(ii)$, and part~$(i)$ follows from Steps~1--3.

    \emph{Step $7$ (exceptional set)}. At $\psi=\pi$, $\sin{\psi}=0$, $1+\cos\psi=0$ and $g(\pi)=0$, so every point of $\mathcal{E}$ is an equilibrium; there $u=-v/r$, i.e., the agent moves CW on a circle. Write $\psi=\pi-\delta$. Then $1+\cos\psi=2\sin^2(\delta/2)$ and $g(\psi)=\cos^a(\delta/2)\sin(\delta/2)$ for small $|\delta|$, so $\dot{\delta}=k\cos^a(\delta/2)\sin{(\delta/2)}-2v\sigma(\rho)\sin^2(\delta/2)$. Since $\sigma$ is bounded on compact sets, there are $L,\delta_0>0$ with $|\dot{\delta}|\leq L|\delta|$ and $\delta \dot{\delta}\geq \frac{k}{4}\delta^2$ for $|\delta|\leq \delta_0$ and $\rho$ in any compact set. The first inequality and Gronwall's lemma show that $\delta(t)=0$ at some $t$ if and only if $\delta(t)\equiv0$; hence $\mathcal{E}$ is invariant, solutions starting on it are unique, and no solution starting in $\mathcal{D}$ reaches it (consistently with $V\to \infty$ on $\mathcal{E}$). The second inequality shows that $|\delta|$ grows exponentially near $\mathcal{E}$, i.e., $\mathcal{E}$ is repelling. $\mathcal{E}$ is a one-dimensional embedded submanifold of the two-dimensional manifold $\mathcal{X}$; hence it has zero measure. Finally, $\mathcal{X}$ is diffeomorphic to $\mathbb{R}\times \mathbb{S}^1$, a vector bundle over the compact manifold $\mathbb{S}^ 1$,  and by (\cite{bhat2000topological}, Thm. $1$), no continuous vector field on $\mathcal{X}$ has a globally asymptotically stable equilibrium.
\end{proof}
We close this section with three remarks: on the role of each term of the law, on the exceptional set $\mathcal{E}$, and on the choice of gains.
\begin{remark}
    \label{rem:des_rat}
    The three terms of eqn.~\eqref{eq:lead_guid} play distinct roles. The term $(v/r)\cos\psi$ cancels the drift of $\psi$ in eqn.~\eqref{eq:uni_pol}. The term $v\sigma(\rho)(1+\cos{\psi})$ turns the agent towards the orbit, and towards the outside near the safety circle; the factor $1+\cos{\psi}$ makes the coupling vanish quadratically at the CW heading $\psi=\pi$. This guarantees uniqueness of solutions near $\mathcal{E}$ (Step $7$ of the proof) and prevents the CW orbit from becoming a finite-time repeller, i.e., a point from which several solutions emanate. The term $-kg(\psi)$ aligns the heading with the CCW tangent. Finite-time convergence comes from the fractional powers $\text{sig}^a$ and $\text{sig}^b$ with $b=a/(2-a)$, which make the lowest order part of the closed loop a homogeneous system of negative degree. With $a=1$, the same law is Lipschitz and the convergence is only exponential.
\end{remark}
Theorem~\ref{thm:lead_guid}$(iii)$ shows that $\mathcal{E}$ cannot be removed by a better continuous law; in practice it can be handled by a short initialisation.
\begin{remark}
    \label{rem:almost_global}
    By Theorem~\ref{thm:lead_guid} $(iii)$, the exclusion of the measure-zero set $\mathcal{E}$ is unavoidable for continuous feedback. A leader that starts exactly on $\mathcal{E}$ (exactly CW tangential) can leave it by going straight ($u=0$) for an arbitrarily short time, because $\dot{\psi}=v/r>0$ at $\psi=\pi$ by eqn.~\eqref{eq:uni_pol}; afterwards Theorem~\ref{thm:lead_guid} applies. With this one-shot initialisation, the leader converges from every initial condition with $r(0)>r_s$.
\end{remark}
Finally, since the agents have different speeds and radii, it is convenient to choose the gains once, in normalised form.
\begin{remark}
    \label{rem:scal_tun}
    With $k=\bar{k}v/R$, $s_\infty=\bar{s}_\infty/R$, $\ell=\bar{\ell}R$ and $r_s=\bar{r}_sR$, eqn.~\eqref{eq:lead_polar}, written in the variables $(\rho/R,\psi)$ and the time $tv/R$, does not depend on $v$ or $R$. Hence, $T(\bm{x})=(R/v)\bar{T}(\rho/R,\psi)$; the settling time scales with the circular path time constant $R/v$, and the same normalised gains can be used for all agents. The safety barrier is guaranteed by Theorem~\ref{thm:lead_guid}$(i)$ for any turn rate authority. However, the bound in eqn.~\eqref{eq:lead_limits} grows when the leader starts close to the safety circle while heading towards the target, as physically required: avoiding the disc then requires a small turning radius. With a turn-rate limit $\bar{u}$, a sufficient condition for the law to remain unsaturated is $U(V(\bm{x}(0)))\leq\bar{u}$.
\end{remark}
\begin{algorithm}[t]
\caption{Follower $i$ with parent $j=\mathrm{par}(i)$}
\label{alg:follower}
\begin{algorithmic}[1]
\Require own speed $v_i$; gains $a,k,\sigma$ of eqn.~\eqref{eq:lead_guid}; window parameter $\Delta_{\min}>0$; hold gains $C_1,C_2>0$
\State $F_i\gets0$; integrate own odometry $(\hat{\bm{p}}_i,\hat\gamma_i)$ in $\mathcal{O}_i$ for all $t\ge0$
\While{$F_j=0$} \Comment{\textsc{Hold}}
    \State apply any bounded turn rate, e.g., $u_i=C_1\sin\eta_{ij}+C_2\sin\beta_{ij}$
\EndWhile
\State $t_a\gets t$;\ \ $\bm{M}_i\gets\bm{0}$,\ $\bm{m}_i\gets\bm{0}$ \Comment{\textsc{Localise}}
\Repeat
    \State $u_i\gets0$ (straight flight); accumulate $\bm{M}_i,\bm{m}_i$ as in eqn.~\eqref{eq:Mm} and the $\hat\gamma_j-\hat\gamma_j(t_a)$
\Until{$|\hat\gamma_j(t)-\hat\gamma_j(t_a)|\ge\Delta_{\min}$ \textbf{and} $\psi_i(t)\neq\pi$}
\State $t_b\gets t$;\ \ $[\hat{\bm{c}}_i^\top,\hat R_j]^\top\gets\bm{M}_i^{-1}\bm{m}_i$;\ \ $\hat\omega_j\gets\big(\hat\gamma_j(t_b)-\hat\gamma_j(t_a)\big)/(t_b-t_a)$;\ \ $R_i\gets v_i/\hat\omega_j$
\State choose $r_{s,i}\in\big[0,\min\{R_i,r_i(t_b)\}\big)$, where $r_i=\|\hat{\bm{p}}_i-\hat{\bm{c}}_i\|$
\Loop \Comment{\textsc{Guide}}
    \State compute $r_i$ and $\psi_i$ from $(\hat{\bm{p}}_i,\hat\gamma_i)$ and $\hat{\bm{c}}_i$ via eqn.~\eqref{eq:head_err}; apply guidance law in eqn.~\eqref{eq:lead_guid} with $(v_i,R_i,r_{s,i})$
    \If{$r_i=R_i$ \textbf{and} $\psi_i=0$} $F_i\gets1$ \Comment{\textsc{Settled}}
    \EndIf
    \State (optional) keep accumulating $\bm{M}_i,\bm{m}_i$ and refresh $\hat{\bm{c}}_i$, $\hat\omega_j$ periodically
\EndLoop
\end{algorithmic}
\end{algorithm}
\section{Bearing-only followers and finite-time circumnavigation of the group}
\label{sec:foll_guid}
This section first shows that a follower can localise the target exactly from the bearings of a settled parent, then states the follower algorithm, and finally proves that the whole group settles in finite time.
\subsection{Exact localisation of a settled parent's circle}
\label{subsec:par_loca}
Consider a follower $i$ and its parent $j=\text{par}(i)$. Once $j$ is on its circular path, its position satisfies $\bm{p}_j=\bm{c}+R_j\bm{e}_r(\gamma_j)$, where $\bm{c}$ is the target position, $R_j$ is the circle's radius, and $\bm{e}_r(\gamma) \coloneqq -\bm{J}\bm{e}(\gamma)=[\sin \gamma, \hspace{2mm} -\cos \gamma]^\top$ is the outward radial unit vector of a CCW tangent direction with heading $\gamma$ (see Fig.~\ref{fig:foll_obs_pair}). Since the LOS direction $\bm{e}(\lambda_{ij})$ is parallel to $\bm{p}_j-\bm{p}_i$, the vector $\bm{J}\bm{e}(\lambda_{ij})$ is orthogonal to it. This gives one scalar equation per time instant that is linear in the unknowns $\bm{c}$ and $R_j$. Expressed in $\mathcal{O}_i$, define
\begin{equation}
\label{eq:phi_i}
    \bm{\phi}_i \coloneqq \begin{bmatrix}
        \bm{Je}(\hat{\lambda}_{ij}) \\ -\cos(\beta_{ij}-\eta_{ij})
    \end{bmatrix} \in \mathbb{R}^3, \quad y_i \coloneqq \left(\bm{Je}(\hat{\lambda}_{ij})\right)^\top \hat{\bm{p}}_i,
\end{equation}
where we used $\left(\bm{Je}(\hat{\lambda}_{ij})\right)^\top \bm{e}_r(\hat{\gamma}_{j})=-\cos(\hat{\lambda}_{ij}-\hat{\gamma}_j)=-\cos{(\beta_{ij}-\eta_{ij})}$. All entries of eqn.~\eqref{eq:phi_i} are computed from the measured $\beta_{ij}$, $\eta_{ij}$ and from its own odometry. Over a window $[t_a,t_b]$ let
\begin{equation}
    \label{eq:Mm}
    \bm{M}_i \coloneqq \int_{t_a}^{t_b} \bm{\phi}_i \bm{\phi}_i^\top \mathrm{d}t, \quad \bm{m}_i \coloneqq \int_{t_a}^{t_b} \bm{\phi}_i y_i \mathrm{d}t.
\end{equation}
Let $\bm{\theta}_i^\star\coloneqq[\bm{c}^\top,R_j]^\top\in\mathbb{R}^3$ collect the unknowns, with $\bm{c}$ expressed in $\mathcal{O}_i$, and let $\hat{\gamma}_j=\hat{\gamma}_i+\eta_{ij}$ be continuous in $t$. The next lemma shows that a short straight flight determines $\bm{\theta}_i^\star$ exactly, and that the parent's angular rate follows from its heading.

\begin{lemma}[Exact bearing-only localisation]
    \label{lem:bear_loca}
    Suppose that on $[t_a,t_b]$, $t_b>t_a$, the parent $j$ moves CCW on a circle with centre $\bm{c}$ and radius $R_j>0$ at angular rate $\omega_j=v_j/R_j$, and that $r_{ij}>0$ for almost all $t\in[t_a,t_b]$. Then:
    \begin{itemize}
        \item[$(i)$] $\bm{\phi}_i(t)^\top\bm{\theta}_i^\star=y_i(t)$ for almost all $t\in[t_a,t_b]$;
        \item[$(ii)$] if $u_i=0$ on $[t_a,t_b]$, then $\bm{M}_i\succ0$ and $\bm{\theta}_i^\star=\bm{M}_i^{-1}\bm{m}_i$;
        \item[$(iii)$] $\omega_j=\big(\hat{\gamma}_j(t_b)-\hat{\gamma}_j(t_a)\big)/(t_b-t_a)$.
    \end{itemize}
\end{lemma}
\begin{proof}
    $(i)$ Multiply $\bm{p}_j-\bm{p}_i=\bm{c}+R_j\bm{e}_r(\gamma_j)-\bm{p}_i$ from the left by $\left(\bm{Je}(\lambda_{ij})\right)^\top$, which annihilates $\bm{p}_j-\bm{p}_i$, and express all vectors in $\mathcal{O}_i$.

    $(ii)$ Suppose $\bm{M}_i \bm{\varsigma}=\bm{0}$ for some $\bm{\varsigma}=[\bm{\nu}^\top,\kappa]^\top\in \mathbb{R}^3$. Then $\int_{t_a}^{t_b}(\bm{\phi}_i^\top \bm{\varsigma})^2\mathrm{d}t=0$. The motions of $i$ and $j$ are smooth on $[t_a,t_b]$ and $r_{ij} \not\equiv 0$, so the zero values of $r_{ij}$ are isolated and $\bm{\phi}_i$ is continuous elsewhere. Hence $\bm{\phi}_i^\top \bm{\varsigma}=0$ except at isolated instants; equivalently, $\bm{\nu}+\kappa\bm{e}_r(\gamma_j(t))$ is parallel to $\bm{p}_j(t)-\bm{p}_i(t)$, i.e., $q(s)\coloneqq (\bm{\nu}+\kappa\bm{e}_r(s)) \times (\bm{d}+R_j\bm{e}_r(s)-s\bm{w})=0$, where $s\coloneqq t-t_a$, $\bm{e}_r(s) \coloneqq \bm{e}_r\left(\gamma_j(t_a)+\omega_js\right)$, $\bm{d}\coloneqq \bm{c}-\bm{p}_i(t_a)$ and $\bm{w}\coloneqq v_i\bm{e}(\gamma_i(t_a))$ (straight motion of $i$). By continuity, $q\equiv0$ on $[0,t_b-t_a]$. Expanding, $q(s)= \bm{\nu} \times \bm{d}-s(\bm{\nu}\times \bm{w})+(R_j\bm{\nu}-\kappa \bm{d})\times\bm{e}_r(s)-\kappa s (\bm{e}_r(s)\times \bm{w})$, where we used $\bm{e}_r \times \bm{e}_r=0$. Here $\bm{e}_r(s)$ rotates at the rate $\omega_j \neq0$, and $\bm{e}_r(s) \times \bm{w}$ is a sinusoid of amplitude $v_i>0$. The functions $1,s,\cos\omega_js,\sin\omega_js,s\cos\omega_js,s\sin\omega_js$ are linearly independent on any interval. The coefficient of the $s$-weighted sinusoid must vanish, which gives $\kappa v_i=0$, i.e., $\kappa=0$; the coefficient of the pure sinusoid must then vanish, which gives $R_j\|\bm{\nu}\|=0$, i.e., $\bm{\nu}=\bm{0}$. Thus $\bm{\varsigma}=\bm{0}$ and $\bm{M}_i \succ 0$. By $(i)$, $\bm{M}_i\bm{\theta}_i^\star=\bm{m}_i$, hence $\bm{\theta}_i^\star=\bm{M}_i^{\mathrm{-1}}\bm{m}_i$.

    $(iii)$ On the circle, $\gamma_j(t)=\gamma_j(t_a)+\omega_j(t-t_a)$, and $\hat{\gamma}_j$ differs from $\gamma_j$ by the constant rotation between $\mathcal{O}_i$ and the global frame.   
\end{proof}
\begin{remark}
    \label{rem:recon_lem}
    Lemma~\ref{lem:bear_loca} gives an exact reconstruction from data collected over an arbitrarily short window, i.e., localisation in finite time. It uses neither the range $r_{ij}$ nor the parent's speed, radius or target information. A straight path is the simplest sufficient excitation. The same proof shows that a constant turn rate $u_c \notin \{\omega_j,2\omega_j,\omega_j/2,-\omega_j\}$ also works (for instance, any $|u_c|>2\omega_{\max}$ if an upper bound $\omega_{\max}$ on the parents' angular rates is known), because the frequencies $\omega_j$, $u_c$ and $\omega_j-u_c$ are then distinct. With noisy measurements, $\bm{M}^{\mathrm{-1}}_i\bm{m}_i$ is the least squares estimate. Its accuracy improves with the excitation accumulated in $\bm{M}_i$, which is why the window is closed once the parent has turned by a prescribed angle $\Delta_{\min}$.
\end{remark}
%
\subsection{Follower algorithm}
\label{subsec:fol_alg}
Each leader applies the guidance law defined in eqn.~\eqref{eq:lead_guid} from $t=0$ with its measured range and bearing and sets $F_l \leftarrow 1$ when $r_l=R_l$ and $\psi_l=0$. Each follower runs Algorithm~\ref{alg:follower}. In the \textsc{Hold} phase, the follower may use any bounded turn rate; the bearing-pursuit law in Algorithm~\ref{alg:follower} is one choice, which keeps the follower from straying far from its parent. In the \textsc{Localise} phase it goes straight and applies Lemma~\ref{lem:bear_loca}. In the \textsc{Guide} phase, it uses the leader law defined in eqn.~\eqref{eq:lead_guid} with respect to the reconstructed target and navigates by odometry. The optional refinement in the \textsc{Guide} phase does not change the estimate in the ideal setting (the linear system of Lemma~\ref{lem:bear_loca} is consistent and has a unique solution), but it averages measurement noise and compensates odometry drift. The test $\psi_i\neq\pi$ in the \textsc{Localise} phase uses the current estimate $\bm{M}_i^{-1}\bm{m}_i$, which is already exact by Lemma~\ref{lem:bear_loca}$(ii)$.
\subsection{Finite-time circumnavigation of the group}
\label{subsec:group}
We now combine Theorem~\ref{thm:lead_guid} and Lemma~\ref{lem:bear_loca}. For a follower $i$, let $t_{a,i}$ and $t_{b,i}$ be the start and the end of its \textsc{Localise} phase, $\tau_i\coloneqq t_{b,i}-t_{a,i}$ the length of its localisation window, and $T_i^G\coloneqq T(\bm{x}_i(t_{b,i}))$ the settling time of the guidance law (Theorem~\ref{thm:lead_guid}) from its state at $t_{b,i}$. For every agent $i$, let $T_i$ denote its settling time, let $T^\star\coloneqq\max_iT_i$, and, for a follower $i$, let $\mathcal{P}(i)$ be the set of followers on the path from $i$ to its leader, including $i$. The next theorem shows that settling propagates along the information graph, one level at a time, and that each level takes a finite time.

\begin{theorem}[Finite-time circumnavigation of the group]
    \label{thm:group_conv}
    Consider a system of agents governed by kinematics defined in eqn.~\eqref{eq:uni_kin}. Let Assumptions~\ref{assum:path} and~\ref{assum:data_rec} hold. Let every leader $l$ start with $r_l(0)>r_{s,l}$ and $\psi_l(0)\neq\pi$ and apply control law defined in eqn.~\eqref{eq:lead_guid}, and let every follower run Algorithm~\ref{alg:follower}. Then:
    \begin{itemize}
        \item[(i)] every agent $i$ settles at a finite time $T_i$, i.e., $r_i(t)=R_i$ and $\psi_i(t)=0$ for all $t\geq T_i$, with $R_i$ given by eqn.~\eqref{eq:R_i} for the followers;
        \item[(ii)] for every follower $i$ with parent $j$, $\tau_i=\Delta_{\min}/\omega_{l(i)}$ up to an arbitrarily short extension, and
        \begin{equation}
            \label{eq:T_i}
            T_i\leq T_j+\tau_i+T_i^G;
        \end{equation}
        hence $T^\star\leq\max_{l\in\mathcal{L}}\big(T_l+\max_{i}\sum_{k\in\mathcal{P}(i)}(\tau_k+T_k^G)\big)<\infty$, with the inner maximum over the followers of the tree of $l$, and eqn.~\eqref{eq:obj} holds;
        \item[(iii)] for $t\geq T^\star$, the agents of each tree move on concentric circles centred at the target with the common angular rate $\omega_l$.
    \end{itemize}
\end{theorem}
\begin{proof} 
    As in finite-time bearing-based formation control~\cite{trinh2021finite}, we proceed by induction on the depth. \textit{Depth $0$}. By Theorem~\ref{thm:lead_guid}, every leader settles in finite time $T_l$. For $t\geq T_l$ it moves CCW on the circle of radius $R_l$ centred at the target, with turn rate $\omega_l$; it raises $F_l$ at $T_l$.

\begin{figure*}
    \centering
        \begin{subfigure}[b]{0.32\textwidth}
        \centering    
        \includegraphics[width=\linewidth]{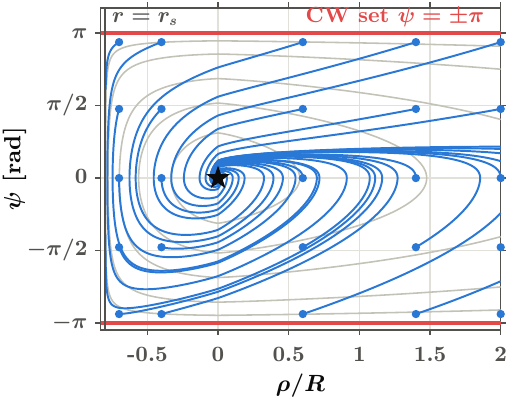}
        \caption{Trajectories and level sets of $V$}
        \label{fig:traj_lead}
    \end{subfigure}
    \begin{subfigure}[b]{0.32\textwidth}
        \centering
        \includegraphics[width=\linewidth]{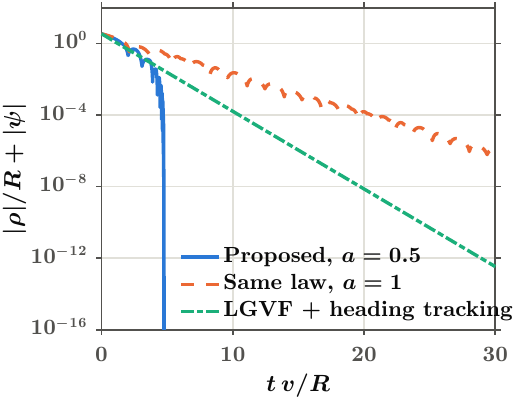}  
        \caption{Convergence (log scale)}
        \label{fig:err_lead}
    \end{subfigure}
    \begin{subfigure}[b]{0.31\textwidth}
        \centering
        \includegraphics[width=\linewidth]{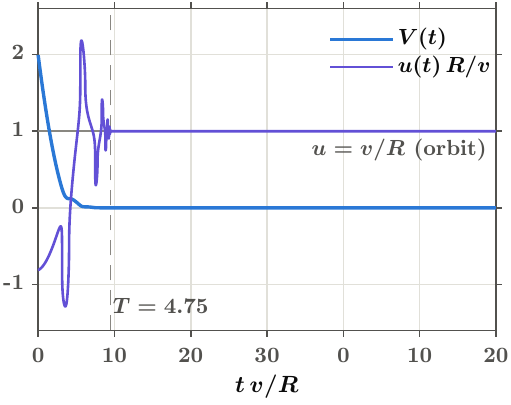}  
        \caption{$V(t)$ and turn rate}
        \label{fig:turn_lead}
    \end{subfigure}
    \caption{Leader law in normalised units ($v=R=1$, $r_s=0.2$). (a) Trajectories of eqn.~\eqref{eq:lead_polar} from $25$ initial conditions (dots) and level sets of $V$: all converge to the circle (star), none enters the safety region $r\leq r_s$, and the CW set $\mathcal{E}$ ($\psi=\pm \pi$ rad) is repelling. (b) Error $|\rho|/R+|\psi|$ for $\left(\rho(0),\psi(0)\right)=(1.5R,2\text{ rad})$: the proposed law reaches $10^{-10}$ at $t=4.75R/v$ and zero in finite time (integration stopped at $10^{-13}$), whereas the Lipschitz version of the same law ($a=1$) and the Lyapunov guidance vector field (LGVF) \cite{lawrence2008lyapunov} with heading tracking converge exponentially. (c) $V(t)$ is non-increasing, and the turn rate settles exactly at $v/R$.}
    \label{fig:sim_lead}
\end{figure*}
\begin{figure*}[t]
    \centering
    \begin{subfigure}[b]{6.6cm}
        \centering        
        \caption{Trajectories (thick: final orbits)}
        \includegraphics{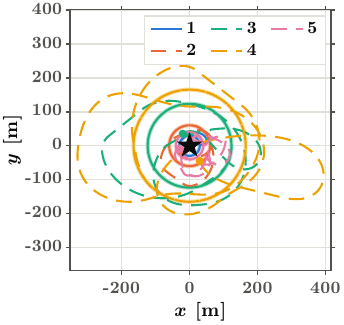}
        \label{fig:case1_a}
    \end{subfigure}\hfill
    \begin{subfigure}[b]{10.5cm}
        \centering
        \caption{Errors w.r.t. the true target ($\blacktriangledown$: flag raised)}
        \includegraphics{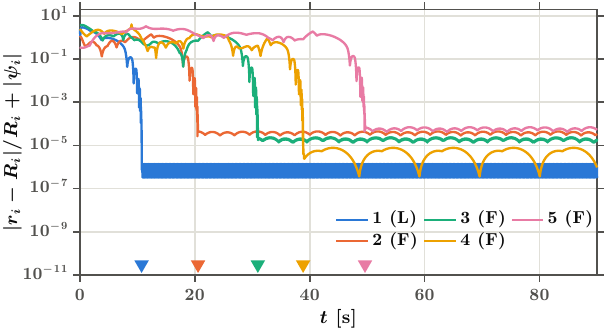}        
        \label{fig:case1_b}
    \end{subfigure}

    \vspace{1mm}

    \begin{subfigure}[b]{8.55cm}
        \centering
        \caption{Phases of Algorithm~\ref{alg:follower}}
        \includegraphics{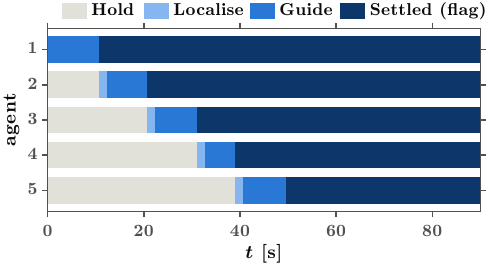}
        \label{fig:case1_c}
    \end{subfigure}\hfill
    \begin{subfigure}[b]{8.55cm}
        \centering
        \caption{Control inputs}
        \includegraphics{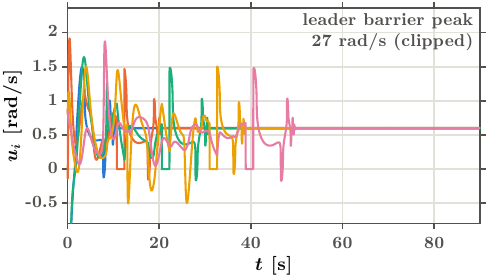}
        \label{fig:case1_d}
    \end{subfigure}
    \caption{Case $1$ (single leader, chain of depth four). (a) Trajectories; dashed lines are followers and thick light circles are the final orbits. (b) Errors with respect to the true target on a logarithmic scale; each agent's error collapses in finite time, and the triangles mark the flags. (c) Phases of Algorithm~\ref{alg:follower}. (d) Control inputs, which settle at the common value $\omega_1=0.6$\,rad/s; the initial barrier-induced peak of the leader is clipped.}
    \label{fig:sim_one}
\end{figure*}
\begin{figure*}[t]
    \centering
    \begin{subfigure}[b]{6.6cm}
        \centering        
        \caption{Trajectories (thick: final orbits)}
        \includegraphics{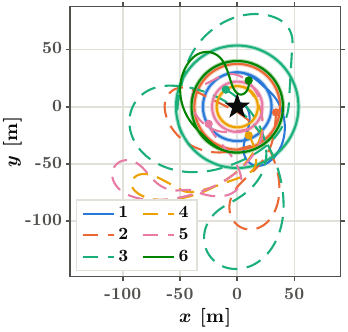}
        \label{fig:case2_a}
    \end{subfigure}\hfill
    \begin{subfigure}[b]{10.5cm}
        \centering
        \caption{Errors w.r.t. the true target ($\blacktriangledown$: flag raised)}
        \includegraphics{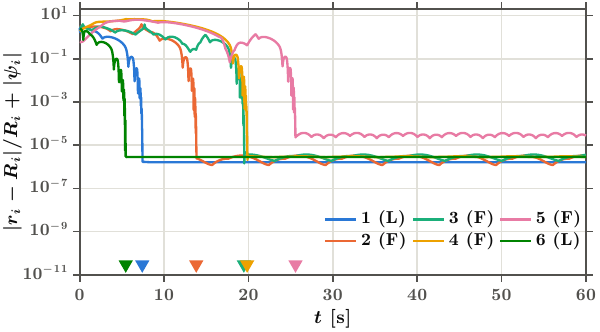}        
        \label{fig:case2_b}
    \end{subfigure}

    \vspace{1mm}

    \begin{subfigure}[b]{8.55cm}
        \centering
        \caption{Phases of Algorithm~\ref{alg:follower}}
        \includegraphics{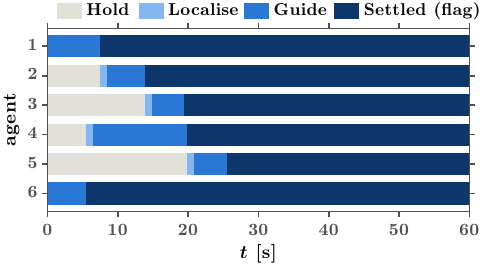}
        \label{fig:case2_c}
    \end{subfigure}\hfill
    \begin{subfigure}[b]{8.55cm}
        \centering
        \caption{Control inputs}
        \includegraphics{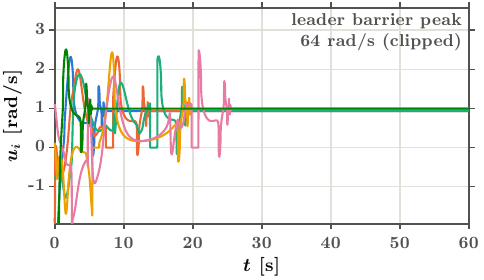}
        \label{fig:case2_d}
    \end{subfigure}
    \caption{Case $2$ (two leaders); subfigures are as in Fig.~\ref{fig:sim_one}. Agents $1-3$ settle at the angular rate $\omega_1=0.93$\,rad/s and agents $4-6$ at $\omega_6=1.0$\,rad/s.}
    \label{fig:sim_two}
\end{figure*}
    \textit{Induction step}. Let $i$ have parent $j$ with depth $\delta(j)$. Assume that $j$ raises its flag at a finite time $T_j$ and moves exactly on the circle of radius $R_j$ centred at the target, with turn rate $\omega_{l(i)}$, for all $t\geq T_j$. On $[0,T_j]$, the turn rate of $i$ is bounded, so its state is well defined; no finite escape is possible since $\|\dot{\bm{p}}_i\|=v_i$. At $t_{a,i}$, the follower switches to \textsc{Localise} and goes straight while $j$ moves on its circle. The parent's heading in $\mathcal{O}_i$ increases at rate $\omega_{l(i)}>0$, so the window closes after $\Delta_{\min}/\omega_{l(i)}$, plus, $\psi_i=\pi$, an arbitrarily short extension (along a straight line, $\dot{\psi}_i=v_i/r_i>0$ at $\psi_i=\pi$). By Lemma~\ref{lem:bear_loca}, $\hat{\bm{c}}_i$ equals the target position in $\mathcal{O}_i$ and $\hat{\omega}_j=\omega_{l(i)}$, hence $R_i=v_i/\omega_{l(i)}$, which is eqn.~\eqref{eq:R_i}. For $t\geq t_{b,i}$, the polar state of $i$ relative to $\hat{\bm{c}}_i$, which is the true target, obeys exactly eqn.~\eqref{eq:lead_polar} with parameters $v_i,R_i,r_{s,i}$, and its initial condition lies in the corresponding set $\mathcal{D}$ because $r_i(t_{b,i})>r_{s,i}$ and $\psi_i(t_{b,i})\neq \pi$. By Theorem~\ref{thm:lead_guid}, agent $i$ settles at $T_i=t_{b,i}+T_i^G<\infty$, which gives eqn.~\eqref{eq:T_i}. It then moves CCW on the circle of radius $R_i$ centred at the target with turn rate $v_i/R_i=\omega_{l(i)}$, and it raises $F_i$. Since $\mathcal{G}_c$ is a finite forest and by Assumption~\ref{assum:path}, the induction covers all the agents, which proves $(i)-(ii)$. Part~$(iii)$ follows because all agents of a tree rotate about the same centre with the same angular rate.
\end{proof}
\begin{table}[h]
\caption{Simulation initial conditions (SI units)}
\label{tab1}
\centering
\begin{tabular*}{\columnwidth}{@{\extracolsep{\fill}}lcccccc@{}}
\toprule
Agent &
\multicolumn{3}{c}{Case 1} &
\multicolumn{3}{c}{Case 2} \\
\cmidrule(lr){2-4}\cmidrule(l){5-7}
&
$(x_i,y_i)(0)$  &
$v_i$  &
$\gamma_i(0)$  &
$(x_i,y_i)(0)$  &
$v_i$  &
$\gamma_i(0)$  \\
\midrule
1 & (2,2)     & 18 & -2.44 & (2,1)     & 28 & -2.53 \\
2 & (-24,-15) & 36 & -1.48 & (34,-5)   & 35 & -1.57 \\
3 & (-20,35)  & 74 & 0.61  & (-10,15)  & 50 & -0.52 \\
4 & (30,-45)  & 99 & -1.19 & (10,-25)  & 18 & -1.05 \\
5 & (-29,-11) & 24 & -1.34 & (-25,-15) & 22 & -1.31 \\
6 & NA         & NA & NA    & (10,23)   & 40 & -1.43 \\
\bottomrule
\end{tabular*}
\end{table}
\begin{figure}
    \centering
        \begin{subfigure}[b]{0.30\textwidth}
        \centering    
        \includegraphics[width=\linewidth]{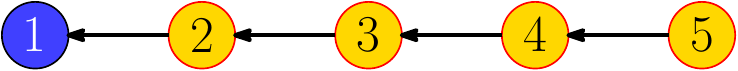}
        \caption{Case $1$: one leader, depth $4$}
        \label{fig:info_one_lead}
    \end{subfigure}
    \hfill
    \begin{subfigure}[b]{0.17\textwidth}
        \centering
        \includegraphics[width=\linewidth]{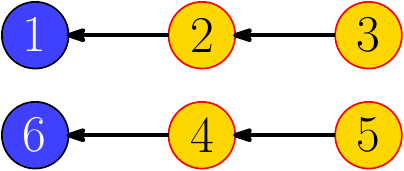}  
        \caption{Case $2$: two leaders}
        \label{fig:info_two_lead}
    \end{subfigure}
    \caption{Information graph $\mathcal{G}_c$ of the two scenarios (leaders in blue, followers in yellow; each arrow points from a follower to its parent).}
    \label{fig:info}
\end{figure}
\begin{table}[t]
\caption{Orbit radii, phase-switching times and settling times (s) in the two scenarios. $t_a$ and $t_b$ delimit the localisation window; $\|\hat{\bm{c}}_i-\bm{c}\|$ is the target-localisation error, limited only by the $1$\,kHz sampling.}
\label{tab:settling}
\centering\footnotesize
\setlength{\tabcolsep}{3pt}
\begin{tabular*}{\columnwidth}{@{\extracolsep{\fill}}lcccccc@{}}
\toprule
 & Agent & $R_i$ [m] & $t_a$ & $t_b$ & $T_i$ & $\|\hat{\bm{c}}_i-\bm{c}\|$ [m] \\
\midrule
\multirow{5}{*}{Case 1} & 1 (L) & 30.0  & --    & --    & 10.73 & -- \\
 & 2 & 60.0  & 10.73 & 12.40 & 20.56 & $1.8\times10^{-3}$ \\
 & 3 & 123.3 & 20.56 & 22.23 & 30.96 & $1.8\times10^{-3}$ \\
 & 4 & 165.0 & 30.96 & 32.63 & 38.84 & $4.4\times10^{-4}$ \\
 & 5 & 40.0  & 38.84 & 40.51 & 49.61 & $1.8\times10^{-3}$ \\
\midrule
\multirow{6}{*}{Case 2} & 1 (L) & 30.0  & --    & --    & 7.41  & -- \\
 & 6 (L) & 40.0  & --    & --    & 5.45  & -- \\
 & 2 & 37.5  & 7.41  & 8.48  & 13.80 & $2.8\times10^{-5}$ \\
 & 3 & 53.6  & 13.80 & 14.88 & 19.45 & $3.6\times10^{-5}$ \\
 & 4 & 18.0  & 5.45  & 6.45  & 19.84 & $1.7\times10^{-6}$ \\
 & 5 & 22.0  & 19.84 & 20.84 & 25.57 & $5.3\times10^{-4}$ \\
\bottomrule
\end{tabular*}
\end{table}
%
\section{Simulation results}
\label{sec:sim}
Unless stated otherwise, all agents use the normalised gains $a=0.5$ (so $b=1/3$), $k=2v/R$, $s_\infty=1/R$, $\ell=R/2$ and $c_b=1$ in eqn.~\eqref{eq:shap_range}--\eqref{eq:lead_guid} (Remark~\ref{rem:scal_tun}). Followers use $\Delta_{\min}=1$\,rad, $C_1=C_2=1\,\text{rad/s}$ and $r_{s,i}=\min \{0.2R_i,r_i(t_b)/2\}$. The controllers are implemented in sampled-data form with a zero-order hold at $1$\,kHz, and the unicycles are propagated exactly between samples. Flags are raised when $|r_i-R_i|/R_i\leq 2\times 10^{-6}$ and $|\psi_i|\leq 2\times 10^{-6}$\,rad. These tolerances reflect the finite sampling rate: in continuous time the errors vanish exactly.
\subsection{Leader law}
\label{subsec:lead_sim}
Fig.~\ref{fig:sim_lead} illustrates Theorem~\ref{thm:lead_guid}. All trajectories in Fig.~\ref{fig:traj_lead} converge to the circle without entering the safety region, and the clockwise set $\mathcal{E}$ repels nearby trajectories. Fig.~\ref{fig:err_lead} compares, on a logarithmic scale, the proposed law with two baselines that use the same range and bearing information: the same law with $a=1$, which is Lipschitz, and the LGVF of~\cite{lawrence2008lyapunov,frew2008coordinated} combined with heading tracking at the same gain $k$. The proposed law drops from $10^{-2}$ to $10^{-10}$ in $0.33R/v$ and then reaches zero. The Lipschitz version needs $11.7R/v$ to reach $10^{-2}$ and has not reached $10^{-6}$ after $30R/v$, while the LGVF needs $5.9R/v$, $15.1R/v$ and $24.3R/v$ to reach $10^{-2}$, $10^{-6}$ and $10^{-10}$ respectively.

%
\subsection{Multi-agent scenarios}
\label{subsec:mult-agent}
We use initial positions, headings and speeds given in Table~\ref{tab1}. In Case $1$, leader $1$ has $R_1=30$m and $r_{s,1}=1$m, and the information graph is the chain of depth four in Fig.~\ref{fig:info_one_lead}, This is the most demanding graph for four followers, because each follower has to wait for all the agents ahead of it. In Case $2$, leaders $1$ and $6$ have $R_1=30$m, $r_{s,1}=1$m and $R_6=40$m, $r_{s,6}=5$m, and two chains of depth two are attached to them (see Fig.~\ref{fig:info_two_lead}). The follower radii follow from eqn.~\eqref{eq:R_i} and are listed in Table~\ref{tab:settling}.

\textit{Case $1$.} Figs.~\ref{fig:case1_b} and~\ref{fig:case1_c} show the sequential, finite-time cascade. The leader settles at $T_1=10.73$s. Each follower goes straight for $1.67$s ($\Delta_{\min}/\omega_1$), reconstructs the target's position, and settles $6-9$s after the end of its localisation window (see Table~\ref{tab:settling}). The whole group settles at $T^{\star}=49.6$s. The leader starts only $2.8$m from the target and heads almost straight at it at $18$m/s, so the barrier term makes it turn sharply. Its range never drops below $2.0$m ($>r_{s,1}$), at a price of a short turn-rate peak of $26.5$\,rad/s, which corresponds to a small turning radius required to avoid the safety disc from this initial condition (Remark~\ref{rem:scal_tun}); the same happens for leader $1$ of Case $2$, which starts $2.2$m from the target (peak $63.9$\,rad/s, minimum range $1.6$m). With a hard turn-rate limit, such initial conditions should be excluded, e.g., by requiring $r_l(0)\geq r_{s,l}+v_l/\bar{u}$. The follower turn rates remain below $1.92$\,rad/s. The residual errors of order $10^{-5}$ in Fig.~\ref{fig:case1_b} are due to the finite sampling rate and vanish in continuous time.

\emph{Case $2$ and the role of multiple leaders}. With two leaders, the two trees evolve in parallel, and the longest path has only two hops, so the group settles at $T^{\star}=25.6$s, about half of Case $1$ (Fig.~\ref{fig:sim_two}). The final configuration consists of two rigid sub-formations rotating at $\omega_1=0.93$\,rad/s and $\omega_6=1.0$\,rad/s. This illustrates a trade-off: more leaders shorten the chains, which reduces the settling-time bound and the number of hops over which estimation errors can propagate, at the cost of more target sensors and of several, possibly different angular rates. A single leader produces one rigid formation of the whole group.

\section{Conclusion}
\label{Sec:Conclusion}
In this paper, we have presented a distributed guidance scheme with which a heterogeneous group of constant-speed unicycles circumnavigates a stationary target in finite time when only a few agents sense the target. The leaders use a new continuous range-and-bearing law with a target safety barrier. Its finite-time convergence holds from all initial conditions outside a closed set of zero measure, which is optimal for continuous feedback. The followers use only the bearing and the relative heading of one neighbour, along with a single-bit flag. They reconstruct the target exactly from bearings collected over an arbitrarily short window, and then apply the same finite-time law. Because every stage settles in finite-time, the cascade argument along the information graph is exact, and the group settling time admits an explicit bound. Simulation studies confirm the results.

Future work includes: moving targets, for which follower localisation must be combined with target motion estimation; guaranteed inter-agent collision avoidance during transients; prescribed phase spacing on common circles; fixed-time and prescribed-time versions of the leader law; switching information graphs; and hardware experiments.

\bibliographystyle{IEEEtran}        
\bibliography{cas-refs}

\begin{IEEEbiography}[{\includegraphics[width=1in,height=1.25in,clip,keepaspectratio]{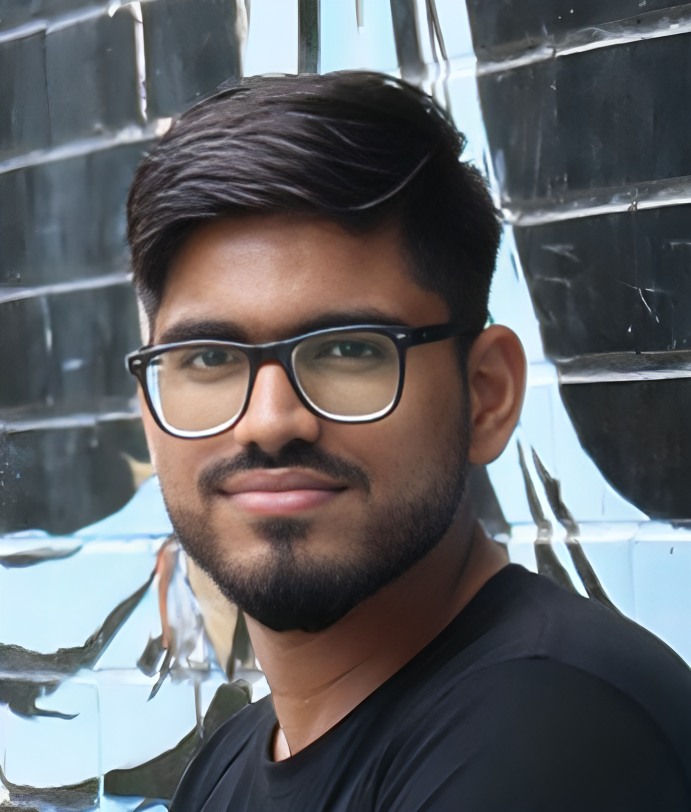}}]{Kushal P. Singh} (Memebr, IEEE) received the B.tech. degree in electrical engineering from Galgotia College of Engineering $\&$ Technology, Greater Noida, India, in 2019. He currently working toward the Ph.D. degree with the Department of Electrical Engineering, Indian Institute of Technology, Kanpur.

His research interests include path planning problems for autonomous vehicles and multi-agent systems.
\end{IEEEbiography}

\begin{IEEEbiography}[{\includegraphics[width=1in,height=1.25in,clip,keepaspectratio]{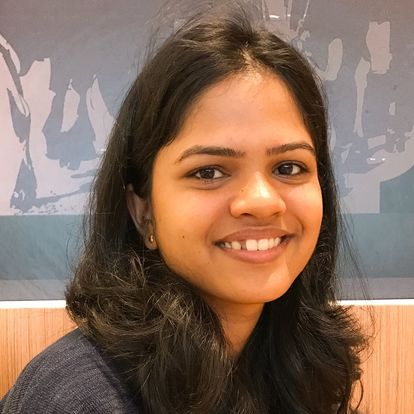}}]{Twinkle Tripathy} (Senior Memeber, IEEE) received the dual M.Tech. and Ph.D. degrees in systems and control engineering from IIT Bombay, Mumbai, India, in December 2016.

Till August 2020 she was with the school of Electrical and Electronic Engineering, NTU, Singapore, and with the faculty of Aerospace Engineering, Technion--Israel Institute of Technology, Haifa, Israel, as a Postdoctoral Fellow. She is currently an Assistant Professor with the Department of Electrical Engineering, IIT Kanpur, Kanpur, India. Her research interests include control and guidance of autonomous systems, consensus problems in multi-agent systems and opinion dynamics.
\end{IEEEbiography}

\end{document}